\documentclass[journal]{IEEEtran}

\ifCLASSINFOpdf

\else

\fi

\PassOptionsToPackage{table}{xcolor}
\usepackage{amsmath}
\usepackage{amssymb}
\usepackage{amsfonts}
\usepackage{tabularx}
\usepackage{placeins}
\usepackage{subcaption}
\usepackage{rotating}
\usepackage{pdflscape}

\usepackage{algorithmic}

\usepackage{graphicx}
\graphicspath{ {./imagens/} }
\usepackage{tikz}
\usetikzlibrary{shapes.geometric, arrows, positioning, fit}
\usepackage{float}

\tikzset{
    input/.style={rectangle, rounded corners, draw=black, fill=blue!10, minimum height=2em, minimum width=4em, text width=2.5cm, align=center},
    temporal/.style={rectangle, draw=black, fill=green!20, minimum height=4em, minimum width=5em, text width=3cm, align=center},
    spatial/.style={rectangle, draw=black, fill=orange!20, minimum height=4em, minimum width=5em, text width=3cm, align=center},
    permute/.style={trapezium, trapezium left angle=70, trapezium right angle=110, draw=black, fill=red!30, minimum height=2em, text centered},
    head/.style={rectangle, draw=black, fill=purple!20, minimum height=3em, minimum width=4em, text width=2.5cm, align=center},
    arrow/.style={-latex, thick}
}

\usepackage[utf8]{inputenc}
\usepackage[T1]{fontenc}
\usepackage{hyperref}
\usepackage{booktabs}
\usepackage{siunitx}
\usepackage{xcolor}
\usepackage{caption}

\hypersetup{
    colorlinks=true,
    linkcolor=blue,
    filecolor=magenta,      
    urlcolor=cyan,
}

\usepackage[style=ieee,sorting=none,backend=biber]{biblatex}
\usepackage{xcolor}
\usepackage{colortbl}
\definecolor{nonsig}{gray}{0.9}

\begin{document}

\title{Global View Transformer for Finger Kinematics Decoding from Short Temporal Windows with Sparse Electrode Sets of HD sEMG}

\author{Luiz José Lucas Barbosa,
        Ricardo Gonçalves Molinari,
        and~Leonardo Abdala Elias,~\IEEEmembership{Senior Member,~IEEE}%
\thanks{L. J. L. Barbosa, R. G. Molinari, and L. A. Elias are with the Department of Electrical and Biomedical Engineering, School of Electrical and Computer Engineering, University of Campinas,
Campinas-SP, Brazil, and Neural Engineering Research Laboratory, Center for Biomedical Engineering, University of Campinas, Campinas-SP, Brazil.}
}

\markboth{}%
{Barbosa \MakeLowercase{\textit{et al.}}: Global View Transformer for Hand Kinematics from HD-sEMG}

\maketitle

\begin{abstract}
    Continuous finger-kinematics decoding from high-density surface electromyography (HD sEMG) requires short temporal windows for responsive control and few electrodes for practical wearable systems. We present the Global View Transformer (GVT), which combines causal temporal attention with attention over learned latent features, and evaluate it on 128-channel HD-sEMG from 21 healthy participants performing eight sinusoidal finger tasks. Using 100-sample (48.7-ms) windows and a seven-point moving average (29-ms delay) for post-processing, participant-specific GVT models reconstructed five joint angles with $R^2 = 0.930 \pm 0.015$ and a mean absolute error of $5.3 \pm 0.7^\circ$. Within individual task segments, $R^2$ remained $0.81$. Jointly reducing the number of electrodes and latent dimension from 128 to 32 decreased $R^2$ by only 0.008 while reducing the number of parameters by approximately 15-fold and CPU inference time from $5.1$ to $0.7$~ms per window. Moreover, saliency ranking, Markowitz selection, learned per-window selection, and three random electrode subsets differed in $R^2$ by only about $0.005$, indicating limited sensitivity to electrode identity across the evaluated 32-electrode configurations. With 128 electrodes, GVT outperformed a Conv(2+1)D network for every participant and achieved performance comparable to ResNet-50 while requiring $5.1$~ms per window, compared to $29.7$~ms. The latter exceeds the $9.7$-ms interval between consecutive windows. GVT also outperformed the Parallel Efficient Transformer (PET), which is designed for 100-ms windows, even after calibration. A shared multi-participant GVT using 32 electrodes and a latent dimension of 128 achieved $R^2 = 0.912$, compared with $0.919$ for participant-specific models using the same electrode subset and a latent dimension of 32. In contrast, leave-one-participant-out evaluation remained challenging, with a median $R^2$ of $0.42$ for the 128-electrode GVT. These results show that GVT can accurately decode continuous finger kinematics from short temporal windows while substantially reducing the number of electrodes and computational cost, although generalization to unseen users remains an open challenge.
\end{abstract}


\IEEEpeerreviewmaketitle

\section{Introduction}
    \IEEEPARstart{H}{igh-density} surface electromyography (HD sEMG) provides a noninvasive proxy for the neural drive to muscles with high spatial and temporal resolution \cite{Merletti2016, Farina2024}. This rich representation of muscle activity has enabled increasingly detailed decoding of hand function, with applications ranging from proportional control of prosthetic hands and wearable human--machine interfaces \cite{Domenico2024, Simpetru2025, Jiang2023, Morales2025} to the assessment of neuromuscular disorders \cite{Shandiz2025}. In particular, the spatially distributed activity recorded across the forearm contains information about the motor commands underlying individual and coordinated finger movements, making HD sEMG a promising interface for restoring or augmenting complex hand function \cite{biomimetics8030328, Quadrelli2025}.

The same richness that makes HD sEMG attractive, however, also complicates its use outside the laboratory. High-density recordings may contain hundreds of channels, increasing the complexity of the acquisition hardware and the amount of data that must be processed continuously. At the same time, accurate control must be obtained from sufficiently short signal segments to preserve responsiveness. These requirements are compounded by the strong variability of sEMG across individuals and recording sessions \cite{Fan2025}, as well as by changes associated with fatigue \cite{Maluf2005}, electrode displacement \cite{Li2021}, arm posture \cite{Rubin2022}, and skin--electrode impedance \cite{Abdoli-Eramaki2012}. Thus, the practical challenge is not simply to decode hand movement accurately, but to determine how much spatial and temporal information is actually required to do so reliably and efficiently.

Deep learning has substantially improved continuous kinematic decoding from sEMG \cite{Xiong2021, Zbinden2024}. Convolutional neural networks have shown that the spatial structure of HD sEMG can support accurate reconstruction of many degrees of freedom of the hand \cite{Simpetru2024}, while recurrent architectures have been used to model the temporal evolution of muscle activity \cite{Hu2018Hybrid}. More recently, attention-based and Transformer architectures have provided an alternative for learning interactions across time and signal representations \cite{Lin2025PET, 10.1145/3447548.3467401}. Despite these advances, accurate decoding has generally been demonstrated using temporal contexts on the order of 100~ms. For example, HD sEMG-based convolutional decoders have used 93.75-ms windows \cite{Simpetru2024}, while recent Transformer-based approaches commonly operate on approximately 100-ms segments \cite{Lin2025PET}. Longer temporal windows provide the decoder with more information, but they also require a longer portion of the signal to be observed before each estimate can be formed. Whether high-accuracy continuous finger-kinematics decoding can be sustained with substantially less temporal context therefore remains an important question.

A similar question arises in the spatial domain. Dense arrays provide broad coverage of forearm muscle activity, but their size is difficult to reconcile with practical wearable interfaces. Previous work has shown that the number and spatial configuration of HD sEMG channels can strongly affect decoding performance \cite{Simpetru2024}. Yet it remains unclear how many of these electrodes are actually necessary for accurate continuous kinematic decoding, or how much of the spatial information is redundant. If a substantially smaller subset of electrodes is sufficient, a further question is whether the specific electrodes retained are critical. Data-driven attribution methods such as gradient-based saliency \cite{Simonyan2014} and occlusion \cite{Zeiler2014} offer natural ways of ranking input channels, while attention-based measures can provide related information in Transformer architectures \cite{Hao_Dong_Wei_Xu_2021, chrysostomou-aletras-2021-enjoy, azarkhalili-libbrecht-2025-generalized}. However, attention weights are not necessarily reliable explanations of model behavior \cite{Jain2019, Wiegreffe2019}, and it is not evident that sophisticated selection strategies will outperform simpler electrode subsets.

These observations raise a common question across the temporal and spatial dimensions of HD sEMG: \emph{how much of the available signal is actually needed for accurate continuous decoding?} In this work, we address this question with the Global View Transformer (GVT), a compact architecture that first models the temporal structure of short temporal windows of HD sEMG and then integrates information across learned latent features. Rather than maximizing decoding performance by increasing temporal context or sensor density, we examine whether high accuracy can be retained when both are constrained. We further ask whether electrode choice becomes important once the array is reduced and whether a decoder learned across participants can generalize beyond the individuals represented during training.

The main contributions of this work are:
\begin{itemize}
    \item We introduce the GVT for continuous finger-kinematics decoding from 48.7~ms of HD sEMG, substantially reducing the temporal context relative to closely related HD sEMG and Transformer-based approaches reported in the literature.

    \item We examine how much spatial information is required by reducing the HD sEMG array from 128 to 32 electrodes together with the latent representation, and compare several strategies for choosing the retained electrodes, including saliency-based ranking, optimization, learned per-window selection, and random subsets. This allows us to assess whether decoding depends more on the number of available electrodes or on their specific locations.

    \item We evaluate participant-specific, participant-generic, and leave-one-participant-out models to distinguish the benefit of pooling data across participants from the more difficult problem of generalization to a previously unseen user.
\end{itemize}

\section{Methods}
    \subsection{Dataset and Experimental Protocol}

We analyzed a publicly available dataset, previously collected in our laboratory, comprising synchronized HD sEMG and 3D hand kinematics \cite{AvilesCarrilloDataset2026}. Twenty-one participants without known neuromusculoskeletal impairment took part (10 women, 11 men; age $27.19 \pm 6.55$ years; body mass $73.52 \pm 16.06$~kg; height $1.68 \pm 0.11$~m). Twenty participants were right-handed, and one (P5) was left-handed. Because all tasks were performed with the dominant hand, the electrode arrays of P5 were placed on the left forearm, mirror-symmetric to those of the other participants. The protocol was approved by the Research Ethics Committee of the University of Campinas (CAAE 80299124.2.1001.5404), and all participants gave written informed consent.

Participants performed eight dynamic sinusoidal tasks with the dominant hand, following a visual reference: flexion--extension (F/E) of the index finger; F/E of the middle finger; coupled F/E of the ring and little fingers; thumb opposition--reposition; index--thumb pinch; middle--thumb pinch; tripod grasp; and five-finger grasp. Each task lasted 45~s and was performed at 0.50 and 0.75~Hz, with three repetitions of each task--frequency combination in randomized order and at least 30~s of rest between trials, totaling 48 trials per participant \cite{AvilesCarrillo2026}.

\subsection{Data Acquisition and Hand Kinematics Model}

HD sEMG was acquired with a wearable platform equipped with two 64-channel RHD2164 front-ends (Intan Technologies, USA), each connected to an $8 \times 8$ electrode grid (GR10MM0808, OT Bioelettronica, Italy) placed over the flexor (FDS) and extensor (EDC) muscles of the forearm, for a total of 128 channels sampled at 2052.52~Hz \cite{Molinari2026}. Signals were recorded in monopolar configuration, and all 128 channels were retained without spatial filtering or channel exclusion; isolated non-finite samples were replaced by the mean of the adjacent valid samples of the same channel. Acquisition was synchronized with a Vicon Vero 2.2 motion-capture system (Vicon Motion Systems, UK; eight cameras, 100~Hz) that tracked 12 retro-reflective markers on the wrist, metacarpal heads, and distal phalanges. Joint kinematics were reconstructed with a reduced biomechanical hand model \cite{AvilesCarrillo2026}. The five model outputs (5 degrees of freedom, DoF), used here as regression targets, were the F/E angles of the metacarpophalangeal (MCP) joints of the index, middle, ring, and little fingers and the opposition--reposition angle of the thumb carpometacarpal (CMC) joint.

\subsection{Signal Preprocessing and Segmentation}
\label{sec:preprocessing}

HD sEMG signals were band-pass filtered between 20 and 450~Hz (fourth-order Butterworth) and notch-filtered at 60~Hz. Joint angles were low-pass filtered at 5~Hz (fourth-order Butterworth) and interpolated onto the HD sEMG time base using cubic splines. All filters were applied forward and backward (zero phase).

Normalization was performed per trial. Each HD sEMG trial was scaled to $[-1, 1]$ using a single minimum and maximum computed over all 128 channels of that trial, and each trial's joint-angle matrix was scaled to $[0, 1]$ using a single minimum and maximum computed over the five angles (Eq.~\ref{eq:norm}). For HD sEMG, scaling each trial separately reduced the effect of trial-to-trial amplitude differences, such as those caused by changes in electrode--skin contact during the session. For the joint angles, it mapped every trial to the same range regardless of movement amplitude. Because the test segment was scaled with these values, normalized test values could fall slightly outside these ranges. The implications for online use are discussed in Section~\ref{sec:limitations}.

\begin{equation}
    \label{eq:norm}
    \tilde{X} = 2\,\frac{X - \min X}{\max X - \min X} - 1, \qquad
    \tilde{Y} = \frac{Y - \min Y}{\max Y - \min Y},
\end{equation}
where $X$ is the $N_s \times 128$ matrix of HD sEMG samples of a trial, $Y$ is the $N_s \times 5$ matrix of joint angles, $N_s$ is the number of samples in the trial, the minima and maxima are taken over all elements of each matrix within the development segment of the trial (see below), and $\tilde{X}$ and $\tilde{Y}$ are the normalized signals used as model input and target; the input window $\mathbf{X}$ of Section~\ref{sec:gvt} is a segment of $\tilde{X}$.

These extrema were computed from the development segment of each trial only (training and validation sets). The test segment was scaled with the same values and was not used to compute them. Since the angle scale was shared by the five outputs of a trial, normalized errors were converted back to degrees by multiplying each test sample's error by the angular range ($\max Y - \min Y$) of its trial. Across trials, this range averaged $124^\circ$ (range $68$--$174^\circ$).

Each trial was segmented into windows of $T = 100$ samples (48.7~ms) with a stride of 20 samples (80-sample overlap), yielding one prediction every 9.7~ms (102.6~Hz). Each time window was paired with the joint-angle sample at its 97th sample, i.e., approximately 1.5~ms before the end of the window. The task is therefore a near-instantaneous reconstruction of the current joint angles, not a prediction of future states.

\subsection{Data Partitioning}
\label{sec:split}

In this work, a window always denotes one 100-sample input, and the development, training, validation, and test sets are sets of such windows. For each trial, the last 10\% of the windows (460 consecutive windows, $\approx$4.5~s) formed the test set, and the first 90\% formed the development set, giving 22{,}080 test windows (48 contiguous blocks) and 198{,}672 development windows per participant. The first four test windows of each block share HD sEMG samples with the last development window and were excluded from the evaluation of the participant-specific and shared models, which were trained on the same participant's development set, leaving 456 windows per block (21{,}888 per participant). Thus, no evaluated window shared HD sEMG samples with any training window. The same test set was used for every model.

Unless otherwise stated, the development set was split randomly into training (80\%) and validation (20\%) subsets. The validation subset was used only for checkpoint selection, early stopping, and learning-rate scheduling; because its windows overlap training windows, it was not used to report performance or to choose among model families. Architectural settings were fixed after a preliminary exploration prior to the experiments reported here.

\subsection{Global View Transformer (GVT)}
\label{sec:gvt}

\begin{figure}[htbp]
    \centering
    \begin{tikzpicture}[scale=0.72, transform shape]
        \tikzset{
            io/.style={rectangle, rounded corners, draw=black, fill=blue!10, minimum height=2.5em, minimum width=5em, text width=4.2cm, align=center, thick},
            temporal/.style={rectangle, draw=black, fill=green!20, minimum height=4em, minimum width=6em, text width=4.2cm, align=center, thick},
            spatial/.style={rectangle, draw=black, fill=orange!20, minimum height=4em, minimum width=6em, text width=4.2cm, align=center, thick},
            permute/.style={trapezium, trapezium left angle=70, trapezium right angle=110, draw=black, fill=red!30, minimum height=2em, text centered, thick, inner sep=4pt},
            head/.style={rectangle, rounded corners, draw=black, fill=purple!20, minimum height=3em, minimum width=5em, text width=4.2cm, align=center, thick},
            arrow/.style={-latex, thick}
        }
        \node (input) [io] {Input window \\ \small{$T \times S$}};
        \node (embedding) [io, below=of input] {Feature projection, \texttt{[CLS]}, positional embedding \\ \small{$(T+1) \times d_\mathrm{model}$}};
        \node (temporal) [temporal, below=of embedding] {Temporal attention block \\ \small{$N_\mathrm{time}$ causal encoders}};
        \node (permute) [permute, below=of temporal] {Axis permutation};
        \node (proj) [io, below=of permute] {Latent-feature projection, positional embedding \\ \small{$d_\mathrm{model} \times d_\mathrm{model}$}};
        \node (spatial) [spatial, below=of proj] {Latent-feature attention block \\ \small{$N_\mathrm{feat}$ non-causal encoders}};
        \node (head) [head, below=of spatial] {Index-0 readout and MLP head};
        \node (output) [io, fill=gray!20, below=of head] {Five joint angles \\ \small{$D_\mathrm{out} = 5$}};
        \draw [arrow] (input) -- (embedding);
        \draw [arrow] (embedding) -- (temporal);
        \draw [arrow] (temporal) -- node[right, midway]{\small{$(T+1) \times d_\mathrm{model}$}} (permute);
        \draw [arrow] (permute) -- node[right, midway]{\small{$d_\mathrm{model} \times (T+1)$}} (proj);
        \draw [arrow] (proj) -- (spatial);
        \draw [arrow] (spatial) -- node[right, midway]{\small{$1 \times d_\mathrm{model}$}} (head);
        \draw [arrow] (head) -- (output);
    \end{tikzpicture}
    \caption{Global View Transformer (GVT). The input window is projected to $d_\mathrm{model}$ latent features, processed by causal temporal attention and, after axis permutation, by non-causal attention among latent features. The vector at index 0 is mapped to the five joint angles.}
    \label{fig:model_architecture_vertical}
\end{figure}
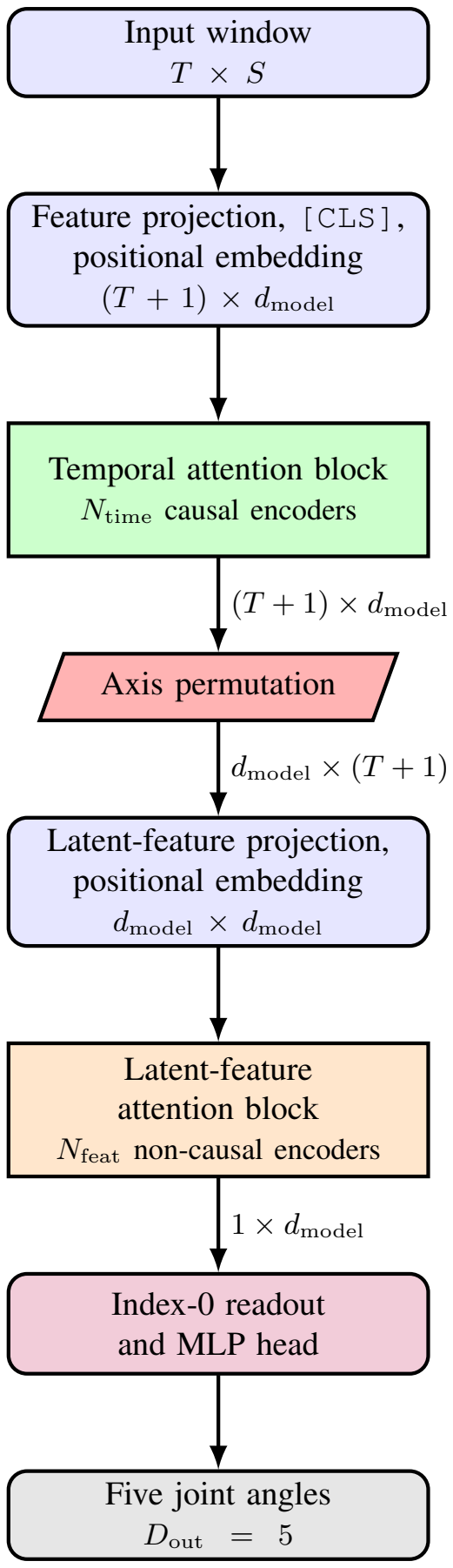

The GVT receives a window $\mathbf{X} \in \mathbb{R}^{T \times S}$, where $T = 100$ samples and $S$ is the number of electrodes ($S = 128$ for the full array or $S = 32$ after selection). It comprises five stages (Fig.~\ref{fig:model_architecture_vertical}):

\paragraph{Feature projection and temporal embedding} A dense layer projects the $S$-dimensional vector at each time step into a $d_\mathrm{model}$-dimensional representation. A learnable \texttt{[CLS]} token is prepended, and a learned positional embedding is added, giving a $(T+1) \times d_\mathrm{model}$ sequence. Because this projection linearly mixes all electrodes, subsequent operations act on learned channel combinations rather than on individual electrodes.

\paragraph{Temporal attention block} $N_\mathrm{time}$ Transformer encoder layers with causal self-attention process the sequence along time, so that each time step attends only to itself and to earlier samples within the window.

\paragraph{Axis permutation and latent-feature projection} The temporal output is permuted to $d_\mathrm{model} \times (T+1)$, so that each latent feature becomes a token whose content is its trajectory over the window. A dense layer projects each $(T+1)$-dimensional trajectory to $d_\mathrm{model}$ dimensions, and a second learned positional embedding is added. This inversion is related to the inverted Transformer (iTransformer) \cite{Liu2024iTransformer}, and attending to the two axes in sequence is loosely related to axial attention \cite{Ho2019Axial}; unlike in iTransformer, however, the tokens are latent features produced by the causal temporal encoder rather than individual input variables.

\paragraph{Latent-feature attention block} $N_\mathrm{feat}$ encoder layers with non-causal (global) self-attention model interactions among the $d_\mathrm{model}$ latent-feature tokens. These tokens represent learned combinations of electrodes, not electrode positions.

\paragraph{Index-0 readout and regression head} The output vector at index 0 of the latent-feature sequence passes through a multilayer perceptron with $d_\mathrm{model} \cdot r_\mathrm{MLP}$ hidden units, GELU activation, and dropout, followed by a linear layer with $D_\mathrm{out} = 5$ outputs.

Under causal masking, the \texttt{[CLS]} token occupies the first temporal position and cannot aggregate information from the window. The readout therefore uses the first latent-feature token after the non-causal block, where information from all latent features can be integrated; the effect of these choices was assessed in the ablation study.

\paragraph{Hyperparameters} All encoder layers use pre-layer normalization \cite{Xiong2020}, $N_h = 4$ attention heads, a feed-forward expansion ratio $r_\mathrm{MLP} = 4$, and dropout $p = 0.4$, with $N_\mathrm{time} = N_\mathrm{feat} = 4$. We used $d_\mathrm{model} = 128$ for the 128-channel model (GVT-128, 1{,}713{,}797 trainable parameters) and $d_\mathrm{model} = 32$ for the 32-channel model (GVT-32, 115{,}109 parameters). The latent dimension of 32 was chosen for a compact model suitable for edge hardware, not by systematic hyperparameter optimization, and should not be interpreted as optimal. A model with the top-32 subset and $d_\mathrm{model} = 128$ (1{,}701{,}509 parameters) was also trained, so that electrode reduction (GVT-128 vs.\ this model) and latent-dimension reduction (this model vs.\ GVT-32) could be compared separately.

\subsection{Training}
\label{sec:training}

All models were trained with the Adam optimizer \cite{Kingma2015} (initial learning rate $10^{-3}$, gradient-norm clipping at 1.0), the Huber loss ($\delta = 1$), and a batch size of 128, for up to 400 epochs. The learning rate was multiplied by 0.75 after 10 epochs without improvement in validation loss, and training stopped after 15 epochs without improvement, with the weights restored to the state with the lowest validation loss. Each configuration was trained once per participant with a fixed random seed (42). Variability across random initializations was not assessed.

\subsection{Post-Processing}
\label{sec:postprocessing}

The only post-processing step was a seven-point centered moving average applied to each output within each test block, for all models. Because it uses three future predictions, it introduces a fixed delay of three prediction intervals (29~ms at 102.6~Hz) and can be implemented online as a causal seven-tap moving average with the same delay. Metrics are reported for both raw and smoothed outputs. No calibration or other post-processing was applied, except for the Parallel Efficient Transformer (PET; Section~\ref{sec:baselines}).

\subsection{Electrode Saliency and Selection}
\label{sec:saliency}

Electrode importance was estimated with gradient saliency \cite{Simonyan2014} from participant-specific 128-channel GVT models. For participant $i$ and task $m$, the saliency of electrode $j$ was defined by Eq.~(\ref{eq:saliency}).

\begin{equation}
    \label{eq:saliency}
    s_{i,m,j} = \frac{1}{N\,T} \sum_{n=1}^{N} \sum_{t=1}^{T} \left| \frac{\partial \mathcal{L}}{\partial X_{n,t,j}} \right|,
\end{equation}

where $\mathcal{L}$ is the mean squared error of window $n$, computed jointly over the five outputs (a single scalar per window, so a single saliency map is obtained rather than one per angle), and the sums run over the $N$ windows of task $m$ and the $T$ samples of each window. The mean squared error was used instead of the Huber training loss; with $\delta = 1$, their gradients differ only by a constant factor whenever all absolute errors in a window are at most 1 in normalized units (Supplementary Material).

Gradients were obtained by automatic differentiation with the weights fixed and dropout disabled, using only development data (2{,}000 windows per task and participant), so test data were not involved in electrode selection. The resulting saliency map and electrode subsets are shown in Fig.~\ref{fig:globalElecHeatmap}.

We compared four 32-electrode configurations:
\begin{itemize}
    \item \textbf{Top-32 by mean saliency (primary):} the 32 electrodes with the highest saliency averaged over participants and tasks.
    
    \item \textbf{Markowitz (Sharpe) selection:} each electrode was treated as an asset, with mean saliency as its expected ``return'' and the covariance of saliency across participants and tasks as its ``risk'' \cite{Markowitz1952}. Among 5{,}000 randomly sampled equal-weight 32-electrode subsets, we selected the one with the highest ratio of mean saliency to portfolio SD (the Sharpe ratio with reference return $r_f = 0$). Because only a small fraction of the possible subsets was evaluated, this is a heuristic rather than an exact optimization.

    \item \textbf{Per-window learned selection:} a selector module trained jointly with the GVT selected 32 of the 128 electrodes independently for each input window, combining a task-weighted saliency prior (computed from the other 20 participants' development sets) with a learned window-specific correction (details in the Supplementary Material). Because the selected subset varied across windows, all 128 channels still had to be acquired, so this approach reduced the model input but not the number of physical electrodes required.

    \item \textbf{Random selection (control):} three 32-electrode subsets drawn uniformly at random with fixed seeds and kept unchanged across participants.
\end{itemize}

\subsection{Baseline Models}
\label{sec:baselines}

We compared the GVT with a Conv(2+1)D network \cite{Tran2018}, a ResNet-50 \cite{He2015} adapted to the $T \times S$ input, and the Parallel Efficient Transformer (PET) \cite{Lin2025PET}, a lightweight Transformer proposed for continuous hand-kinematics estimation from sEMG. All models used the same 128-channel, 100-sample (48.7-ms) input windows, 20-sample stride, five regression targets, data partitions, training procedure (Section~\ref{sec:training}), test set, and output smoothing, so the comparisons reflect architectural differences.

PET was designed for 100-ms input windows \cite{Lin2025PET} and was therefore evaluated outside its native configuration. Because its predictions showed a systematic gain and offset mismatch, we also evaluated an affine-calibrated PET, fitting one gain and offset per participant and joint on the first 20\% of each test segment and evaluating on the remaining 80\%; the same calibration was applied to the other models for comparison. These results reflect limited test-segment calibration rather than zero-calibration performance.

\subsection{Leave-One-Subject-Out Evaluation}
\label{sec:loso}

Cross-participant generalization was assessed with leave-one-subject-out (LOSO) cross-validation over the 21 participants. In each fold, the development sets of 16 participants were used for training, and the final 10\% of each trial of four other participants (rotated across folds) formed the validation set, so that early stopping favored cross-participant generalization. The held-out participant's data were not used to train the decoder or to select its checkpoint, and the test sets of the 16 training participants measured performance on participants seen during training. The main LOSO model was the GVT-128; LOSO was repeated with the GVT-32 to assess reducing the electrodes and the model together. The validation loss was averaged over three consecutive evaluations, with 2{,}000-batch epochs.

In addition to the per-trial scaling (Section~\ref{sec:preprocessing}), each HD sEMG channel was standardized per participant with the mean and SD of that participant's development set, to reduce inter-participant differences in channel amplitude when one model is trained on several participants. The participant-specific models did not use this step, so they differ from the LOSO and shared models in preprocessing as well as in training data.

The held-out participant thus contributed unlabeled development HD sEMG for standardization and per-trial extrema for input and target scaling, but no test-segment data. The top-32 subset, derived from the development data of all participants, was kept fixed across folds. LOSO therefore assesses decoder transferability under predefined electrode and calibration conditions rather than zero-calibration generalization to a completely unseen participant.

To test whether LOSO failures could be explained by atypical electrode placement, the saliency map of each participant was compared with the mean map of the other 20 participants, using a criterion defined after inspecting the LOSO results (Supplementary Material). Because P5 was the only left-handed participant and was recorded with a mirrored electrode arrangement, LOSO results are also summarized without P5 as a sensitivity analysis; results for all 21 participants remain the primary evaluation.

\subsection{Ablation Study}
\label{sec:ablation}

Starting from the GVT-32, seven variants were trained: without the \texttt{[CLS]} token; without the causal mask; without both; with mean pooling instead of the index-0 readout; without the temporal attention block; without the latent-feature attention block; and without the temporal positional embedding. For tractability, the ablation used six participants (P1--P6, numbered in alphabetical order of their anonymized codes, not by performance) and one in five training windows, with the base configuration retrained under the same conditions.

\subsection{Shared Multi-Participant Model}
\label{sec:multi}

To evaluate a shared decoder for participants represented during training, a single GVT was trained on the development data of all 21 participants (same per-participant split, 10{,}000 validation windows per participant, per-participant channel standardization) and evaluated on each participant's test set. It used the 32-electrode Markowitz subset, fixed before the selection methods were compared, with $d_\mathrm{model}=128$ (1{,}701{,}509 parameters), and was compared with the participant-specific GVT-32 using the same subset and with the GVT-128. Because the shared model and the GVT-32 reference differed in latent dimension and input normalization, this comparison does not isolate the effect of pooling data.

\subsection{Computational Cost}

Inference latency was measured on an Intel Core i9-13900H laptop CPU using TensorFlow Lite with a single thread, batch size 1, and no GPU, as the median over 300 inferences after warm-up, for float32 models and with dynamic-range int8 quantization. These measurements compare relative computational cost and are not embedded-device benchmarks.

\subsection{Evaluation Metrics and Statistical Analysis}

For each participant, we computed the coefficient of determination ($R^2$, averaged uniformly over the five outputs), the mean absolute error (MAE) in normalized units and in degrees, and the Pearson correlation coefficient $r$ (averaged over outputs) over the entire test set. Because the test set concatenates eight tasks, the global $R^2$ also reflects differences in mean joint position between tasks, so $R^2$ and $r$ were also computed within each test segment for joints with a within-segment SD above 0.05 (normalized units) and averaged across segments. Values are mean $\pm$ SD across the 21 participants unless otherwise stated.

Comparisons were paired. The Friedman test \cite{Friedman1937} over the 12 models evaluated in all participants served as a global test, and twelve planned pairwise comparisons (Supplementary Table~S1) used the two-sided Wilcoxon signed-rank test with Holm correction \cite{Holm1979}. They addressed (i) the cost of the reduced configuration, (ii) its division between electrodes and latent dimension, (iii) the electrode-selection method, (iv) the comparison with Conv(2+1)D and ResNet-50, and (v) the shared model. PET was excluded from this family because its calibrated metrics use a different subset of windows. Effect size is the matched-pairs rank-biserial correlation $r_{rb}$ \cite{Kerby2014} (positive values favor the first model; small $\geq 0.1$, medium $\geq 0.3$, large $\geq 0.5$), and $\alpha = 0.05$. All other $p$-values (per-joint, ablation, LOSO, and associations between measures) are secondary, uncorrected, and descriptive.

\section{Results}
    \subsection{Participant-Specific Decoding with 128 Electrodes}
\label{sec:res_128}

\begin{figure*}[!t]
    \centering\includegraphics[width=\textwidth]{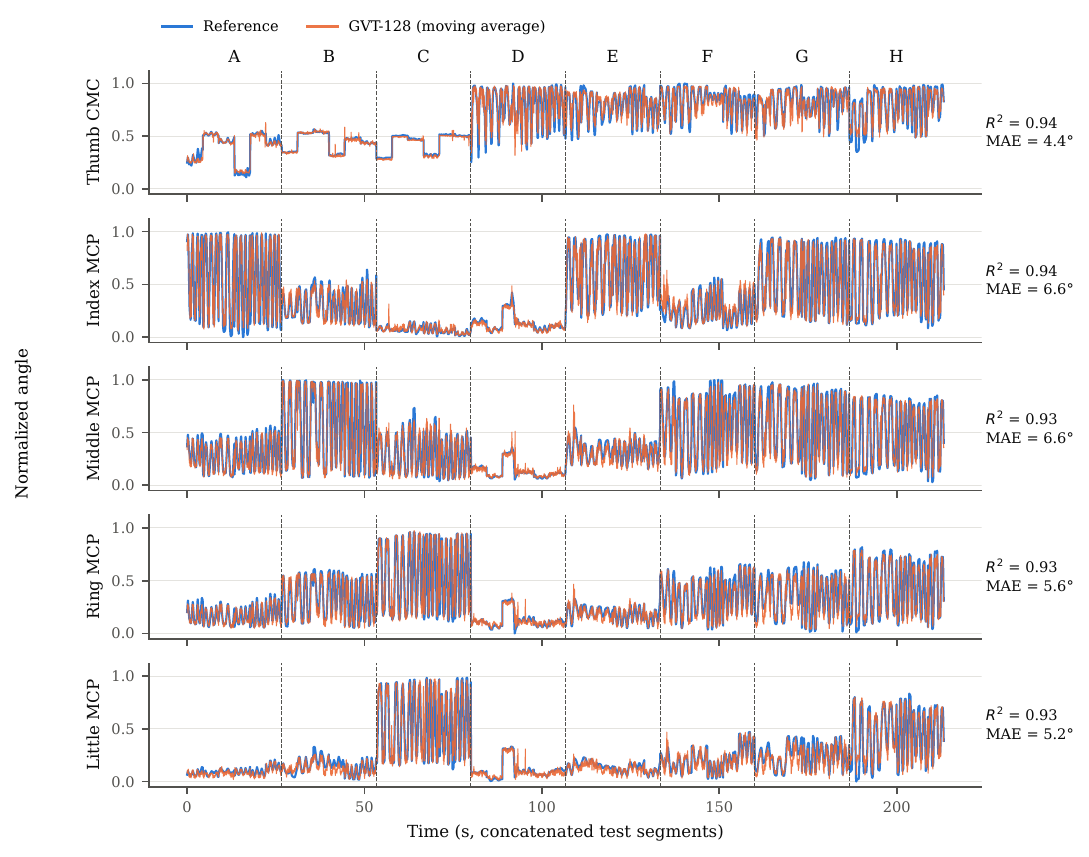}
    \caption{Reference (blue) and GVT-128 predictions after the moving average (orange) for the participant closest to the median $R^2$ (P16). The 48 test segments (the last 10\% of each trial without its first four windows; 456 windows, about 4.4~s each) are concatenated ordered by task, frequency, and repetition; letters A--H mark the tasks: (A) index finger flexion--extension (F/E), (B) middle finger F/E, (C) ring--little fingers F/E, (D) thumb opposition--reposition, (E) index--thumb pinch, (F) middle--thumb pinch, (G) tripod grasp, (H) five-finger grasp. All five angles come from a single regression pass. Angles are normalized per trial.}
    \label{fig:prediction_5050}
\end{figure*}

With all 128 electrodes, the GVT-128 reached $R^2 = 0.930 \pm 0.015$, $r = 0.965 \pm 0.008$, and $\mathrm{MAE} = 5.28 \pm 0.72^\circ$ after smoothing (Table~\ref{tab:main}). The raw network output already reached $R^2 = 0.895 \pm 0.021$ (MAE $6.23^\circ$), so the moving average added about $0.035$. Across participants, $R^2$ ranged from $0.899$ to $0.949$ (median $0.934$) and MAE from $4.2^\circ$ to $7.2^\circ$ (median $5.4^\circ$). Fig.~\ref{fig:prediction_5050} shows the predictions for P16, whose $R^2$ was closest to the median.

Within individual test segments, restricted to joints that moved, $R^2$ was $0.81 \pm 0.05$ and $r$ was $0.93$; these values are lower because the global metrics also reflect differences in mean posture across tasks. Thumb opposition--reposition and middle--thumb pinch were decoded least accurately ($R^2 = 0.73 \pm 0.16$ and $0.76 \pm 0.10$) and the five-finger grasp most accurately ($0.91 \pm 0.03$). Across joints (Supplementary Fig.~S1 and Table~S2), $R^2$ was similar ($0.927$--$0.933$); the thumb CMC and little-finger MCP angles had the smallest errors ($4.2^\circ$ and $4.8^\circ$) and the index and middle MCP angles the largest ($6.2^\circ$ and $5.9^\circ$).

\begin{table*}[!t]
\centering
\caption{Participant-specific performance on the test set (mean $\pm$ SD across 21 participants). ``Raw'': network output; ``MA'': after the seven-point ($\pm 3$ predictions) moving average. Training used 80\% of the development set.}
\label{tab:main}
\small
\setlength{\tabcolsep}{0pt}
\begin{tabular*}{\textwidth}{@{\extracolsep{\fill}}lccccc@{}}
\toprule
\textbf{Model} & \textbf{Params} & \textbf{$R^2$ raw} & \textbf{$R^2$ MA} & \textbf{$r$ MA} & \textbf{MAE MA ($^\circ$)} \\
\midrule
GVT-128 ($d_\mathrm{model}{=}128$) & 1.71~M & $\mathbf{0.895 \pm 0.021}$ & $\mathbf{0.930 \pm 0.015}$ & $\mathbf{0.965 \pm 0.008}$ & $\mathbf{5.28 \pm 0.72}$ \\
GVT-32, top-32 ($d_\mathrm{model}{=}32$) & 0.115~M & $0.887 \pm 0.024$ & $0.922 \pm 0.018$ & $0.961 \pm 0.009$ & $5.73 \pm 0.83$ \\
GVT, top-32 ($d_\mathrm{model}{=}128$) & 1.70~M & $0.884 \pm 0.023$ & $0.924 \pm 0.017$ & $0.962 \pm 0.009$ & $5.52 \pm 0.77$ \\
GVT, learned per window ($d_\mathrm{model}{=}32$) & 0.22~M$^\dagger$ & $0.892 \pm 0.020$ & $0.924 \pm 0.015$ & $0.963 \pm 0.008$ & $5.65 \pm 0.77$ \\
GVT-32, Markowitz & 0.115~M & $0.884 \pm 0.025$ & $0.919 \pm 0.018$ & $0.960 \pm 0.009$ & $5.81 \pm 0.82$ \\
GVT-32, random (draw 1) & 0.115~M & $0.887 \pm 0.023$ & $0.921 \pm 0.017$ & $0.961 \pm 0.008$ & $5.73 \pm 0.80$ \\
GVT-32, random (draw 2) & 0.115~M & $0.884 \pm 0.022$ & $0.919 \pm 0.017$ & $0.960 \pm 0.009$ & $5.80 \pm 0.80$ \\
GVT-32, random (draw 3) & 0.115~M & $0.888 \pm 0.023$ & $0.921 \pm 0.017$ & $0.961 \pm 0.008$ & $5.71 \pm 0.79$ \\
\bottomrule
\multicolumn{6}{@{}l@{}}{\footnotesize $^\dagger$ Including the selector and the 128-channel input projection.}
\end{tabular*}
\end{table*}

\subsection{Electrode Reduction to 32 Channels}
\label{sec:res_selection}

With the 32 electrodes of highest mean saliency and $d_\mathrm{model} = 32$, the GVT-32 reached $R^2 = 0.922 \pm 0.018$ and $\mathrm{MAE} = 5.73 \pm 0.83^\circ$, i.e., $0.008$ below the GVT-128 in $R^2$ and $0.45^\circ$ above in MAE (Table~\ref{tab:main}). The difference was consistent (GVT-128 better in 20 of 21 participants; $p_\mathrm{Holm} = 1.9 \times 10^{-5}$, $r_{rb} = 0.99$; Supplementary Table~S1), but small in absolute terms, while the model size fell from 1.71~M to 0.115~M parameters.

The intermediate model (top-32 subset, $d_\mathrm{model}=128$) reached $R^2=0.924\pm0.017$ and $\mathrm{MAE}=5.52\pm0.77^\circ$. Of the 0.0084 decrease in $R^2$, 0.0063 (75\%) was associated with reducing the electrodes (20/21 participants; $p_\mathrm{Holm}=4.3\times10^{-5}$) and 0.0021 (25\%) with reducing the latent dimension (18/21; $p_\mathrm{Holm}=0.015$; Supplementary Table~S3).

Three random 32-electrode subsets reached $R^2 = 0.921$, $0.919$, and $0.921$ ($0.0006$, $0.0027$, and $0.0001$ below the top-32 subset), although they shared only 7--9 electrodes with it; only the second draw differed consistently (16/21; $p_\mathrm{Holm} = 0.031$). The learned per-window selection was $0.0024$ above the top-32 subset ($p_\mathrm{Holm} = 0.17$) and the Markowitz subset $0.0026$ below it (16/21; $p_\mathrm{Holm} = 0.010$), although the two fixed subsets shared only 11 electrodes. All 32-electrode configurations remained below the GVT-128. The five fixed subsets together covered 99 of the 128 electrodes, and no electrode was common to all. Choosing the electrodes thus changed $R^2$ by at most $0.003$ among fixed subsets (about $0.005$ including the learned selection), less than the $0.006$ associated with reducing the electrodes from 128 to 32.

The group-level selection was also stable when each participant's saliency was excluded in turn (mean Jaccard index with the top-32 subset 0.94; Supplementary Material).

\begin{figure}[!htbp]
    \centering
    \includegraphics[width=3.5in]{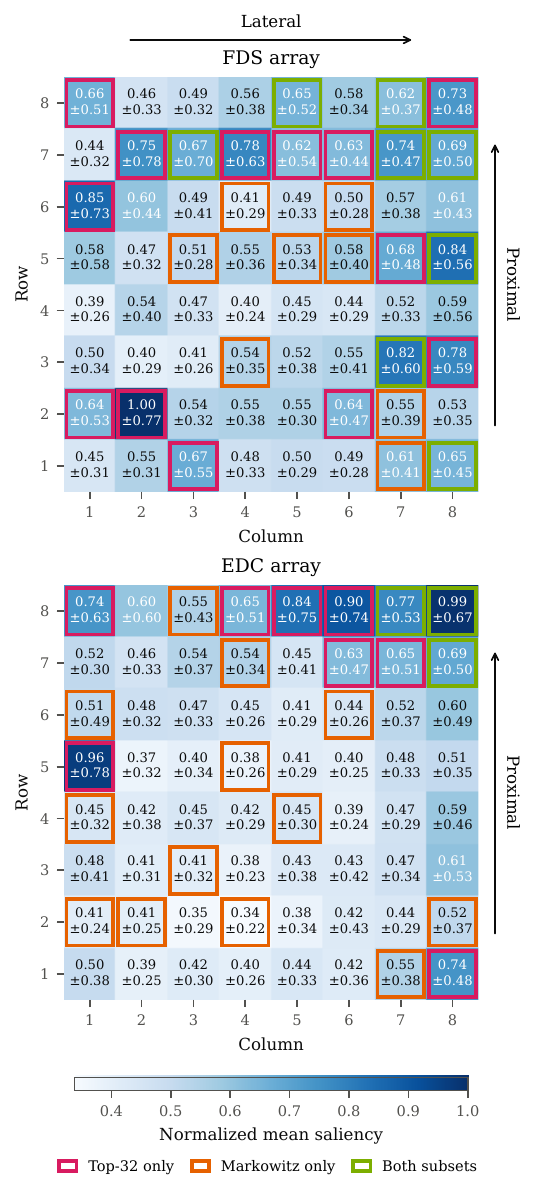}
    \caption{Mean gradient saliency of the 128 electrodes on the two $8 \times 8$ grids, placed over the flexor (FDS) and extensor (EDC) muscles, divided by the maximum. Labels: mean $\pm$ SD across participants and tasks (same scale). Outlines: electrodes only in the top-32 subset (magenta), only in the Markowitz subset (orange), and in both (green).}
    \label{fig:globalElecHeatmap}
\end{figure}

Fig.~\ref{fig:globalElecHeatmap} shows the mean saliency of each electrode. The top-32 subset includes 21 FDS and 11 EDC electrodes, concentrated in rows 7--8 (20 electrodes) and columns 7--8 (14), whereas the Markowitz subset is spread more evenly (16 per grid, 2--5 per row). The top-32 subset has a higher mean saliency but also a higher variability across participants and tasks, so its mean-to-SD ratio is lower (1.62 vs.\ 1.81; Supplementary Fig.~S2). The Markowitz solution was sensitive to the Monte Carlo search and to the reference return $r_f$ (Supplementary Material).

\subsection{Comparison with Baseline Models}
\label{sec:res_baselines}

The GVT-128 outperformed the Conv(2+1)D in all 21 participants ($R^2$ $0.930$ vs.\ $0.912$; MAE $5.28^\circ$ vs.\ $6.36^\circ$; $p_\mathrm{Holm} = 1.1 \times 10^{-5}$; Table~\ref{tab:baselines}), and the GVT-32 also exceeded it in 20 of 21 participants ($\Delta R^2 = +0.010$, uncorrected $p = 2.9 \times 10^{-6}$) with half the parameters. The ResNet-50 achieved similar accuracy to the GVT-128 ($R^2 = 0.926$ vs.\ $0.930$; MAE $5.31^\circ$ vs.\ $5.28^\circ$; $p_\mathrm{Holm}=1.0$) and was 0.004 above the GVT-32 (17/21; uncorrected $p=0.055$), with approximately 200 times more parameters. PET predictions were well correlated with the reference ($r = 0.93 \pm 0.01$), but their gain and offset were poorly matched (uncalibrated $R^2$ $-0.55 \pm 0.91$, negative in 13 of 21 participants). After affine calibration, PET reached $R^2 = 0.859 \pm 0.027$ and $\mathrm{MAE} = 8.1 \pm 1.2^\circ$, below the Conv(2+1)D ($0.911$), GVT-32 ($0.921$), ResNet-50 ($0.923$), and GVT-128 ($0.928$) under the same calibration, which changed the other models' $R^2$ by only $0.001$--$0.002$.

\begin{table*}[!t]
\centering
\caption{GVT and baseline models, all trained with the same 80/20 split and evaluated on the same test set (mean $\pm$ SD across participants). GVT-32: model with the top-32 electrode subset and $d_\mathrm{model} = 32$. PET is reported after affine calibration (Section~\ref{sec:baselines}), on the 80\% of each test segment not used for calibration; under the same calibration, the GVT-128, GVT-32, Conv(2+1)D, and ResNet-50 reached $R^2 = 0.928$, $0.921$, $0.911$, and $0.923$.}
\label{tab:baselines}
\small
\setlength{\tabcolsep}{0pt}
\begin{tabular*}{\textwidth}{@{\extracolsep{\fill}}lccccc@{}}
\toprule
\textbf{Model} & \textbf{Params} & \textbf{$R^2$ raw} & \textbf{$R^2$ MA} & \textbf{$r$ MA} & \textbf{MAE MA ($^\circ$)} \\
\midrule
GVT-128 & 1.71~M & $0.895 \pm 0.021$ & $0.930 \pm 0.015$ & $0.965 \pm 0.008$ & $5.28 \pm 0.72$ \\
GVT-32 & 0.115~M & $0.887 \pm 0.024$ & $0.922 \pm 0.018$ & $0.961 \pm 0.009$ & $5.73 \pm 0.83$ \\
Conv(2+1)D \cite{Tran2018} & 0.25~M & $0.873 \pm 0.024$ & $0.912 \pm 0.019$ & $0.956 \pm 0.010$ & $6.36 \pm 0.91$ \\
ResNet-50 \cite{He2015} & 23.6~M & $0.892 \pm 0.034$ & $0.926 \pm 0.021$ & $0.963 \pm 0.011$ & $5.31 \pm 0.77$ \\
PET \cite{Lin2025PET}, calibrated & 0.22~M & --- & $0.859 \pm 0.027$ & $0.927 \pm 0.015$ & $8.14 \pm 1.24$ \\
\bottomrule
\end{tabular*}
\end{table*}

\subsection{Ablation Study}
\label{sec:res_ablation}

In the exploratory ablation study (six participants, one in five training windows), the base GVT-32 achieved the highest mean $R^2$ (Supplementary Table~S4). Removing the temporal positional embedding produced the largest decrease ($\Delta R^2=-0.020$; lower in all six participants, uncorrected $p=0.031$), whereas the other variants reduced mean $R^2$ by at most 0.005.

\subsection{Leave-One-Subject-Out Generalization}
\label{sec:res_loso}

Performance on held-out participants was much lower than participant-specific performance (Table~\ref{tab:loso}). With the GVT-128, the held-out $R^2$ after smoothing had a median of $0.42$ (interquartile range 0.28--0.50) and a mean of $0.28 \pm 0.43$, pulled down by P5 ($R^2 = -1.38$; $r = 0.23$), for whom every configuration tested failed. The mean correlation was $r=0.67\pm0.15$, and the predicted-to-reference SD ratio (median 0.75) was below 1 in all folds, indicating reduced variability in the predictions. The middle and ring MCP angles transferred best ($R^2 = 0.50$ and $0.44$) and the thumb worst ($-0.20$). The GVT-128 exceeded the GVT-32 by only $0.035$ in held-out $R^2$ (13/21; $p = 0.14$) and $0.025$ in $r$ (15/21; $p = 0.03$).

Only P5 had an atypical saliency map (correlation with the group map $0.18$, other participants $0.31$--$0.69$; robust $z=-2.1$). Reversing the rows of P5's EDC array improved the held-out $R^2$ only partially ($-1.38$ to $-0.97$), and the other participants with the lowest held-out $R^2$ (P14, P20, P15, and P12; $-0.20$ to $0.15$) had typical maps; typicality was not associated with LOSO performance (Spearman $\rho=-0.11$, $p=0.65$; Supplementary Fig.~S3). Excluding P5, the held-out $R^2$ after smoothing was $0.36 \pm 0.21$ (median $0.43$). Held-out performance was related to participant-specific performance (Spearman $\rho = 0.52$, $p = 0.015$; $\rho = 0.49$, $p = 0.027$ without P5), although rankings differed: P15 ranked third in participant-specific $R^2$ ($0.945$) but eighteenth in LOSO ($0.14$).

On the test sets of the 16 training participants, the GVT-128 LOSO models reached $R^2 = 0.83 \pm 0.06$ after smoothing ($0.79 \pm 0.08$ raw), below the participant-specific $0.93$ (GVT-32 LOSO: $0.82 \pm 0.04$; $p = 0.49$), so a model trained on 16 participants did not match participant-specific models even on participants it had seen. The median best epoch across folds was 6. Per-participant LOSO results are shown in Supplementary Fig.~S4.

\begin{table}[htbp]
\centering
\caption{Leave-one-subject-out results (21 folds). Mean and Seen rows: mean $\pm$ SD. Mean, Median, and Mean, no P5: held-out results (test set of the excluded participant), the last without the fold of P5. Seen: test sets of the 16 training participants of each fold. IQR: interquartile range.}
\label{tab:loso}
\small
\setlength{\tabcolsep}{0pt}
\begin{tabular*}{\columnwidth}{@{\extracolsep{\fill}}lccc@{}}
\toprule
 & \textbf{$R^2$ raw} & \textbf{$R^2$ MA} & \textbf{$r$ MA} \\
\midrule
\multicolumn{4}{@{}l@{}}{\textit{GVT-128 (128 electrodes, $d_\mathrm{model} = 128$)}} \\
Mean & $0.20 \pm 0.47$ & $0.28 \pm 0.43$ & $0.67 \pm 0.15$ \\
Median [IQR] & $0.35$ [0.22, 0.45] & $0.42$ [0.28, 0.50] & $0.71$ [0.62, 0.76] \\
Mean, no P5 & $0.29 \pm 0.22$ & $0.36 \pm 0.21$ & $0.69 \pm 0.11$ \\
Seen & $0.79 \pm 0.08$ & $0.83 \pm 0.06$ & --- \\
\midrule
\multicolumn{4}{@{}l@{}}{\textit{GVT-32 (top-32 subset, $d_\mathrm{model} = 32$)}} \\
Mean & $0.15 \pm 0.43$ & $0.24 \pm 0.39$ & $0.64 \pm 0.15$ \\
Median [IQR] & $0.27$ [0.18, 0.35] & $0.36$ [0.27, 0.44] & $0.69$ [0.63, 0.73] \\
Seen & $0.78 \pm 0.06$ & $0.82 \pm 0.04$ & --- \\
\bottomrule
\end{tabular*}
\end{table}

\subsection{Shared Model Across Participants}
\label{sec:res_multi}

The shared GVT (32-electrode Markowitz subset, $d_\mathrm{model}=128$) achieved $R^2 = 0.912 \pm 0.016$ and $\mathrm{MAE} = 6.48 \pm 0.78^\circ$ after smoothing (raw $R^2 = 0.889 \pm 0.018$). Its mean $R^2$ was 0.007 lower than that of the participant-specific GVT-32 with the same subset (better in 4 of 21 participants; $p_\mathrm{Holm}=0.002$) and 0.018 lower than that of the GVT-128 (lower in all 21; $p_\mathrm{Holm}=1.1\times10^{-5}$; Supplementary Table~S1). Per-participant details are given in the Supplementary Material.

\subsection{Computational Cost}
\label{sec:res_cost}

Table~\ref{tab:model_efficiency} reports model size and single-thread CPU latency. The GVT-32 required $0.72$~ms per window in float32 ($0.60$~MB), about one-seventh of the GVT-128 ($5.12$~ms, $6.90$~MB) and less than the Conv(2+1)D ($1.27$~ms). The ResNet-50 required $29.7$~ms ($93.9$~MB), three times the $9.7$-ms interval between windows, so it could not keep pace on this CPU; the other models stayed well below that interval. Dynamic-range int8 quantization reduced model size by a factor of 2--4 but reduced latency only for the ResNet-50 ($10.1$~ms) and PET ($0.22$~ms), as the latency depends on which operators the runtime executes with int8 kernels.

\begin{table}[htbp]
\centering
\caption{Model size and inference latency (Intel i9-13900H, TFLite, 1 thread, batch 1; median of 300 runs).}
\label{tab:model_efficiency}
\setlength{\tabcolsep}{3pt}
\resizebox{\columnwidth}{!}{%
\begin{tabular}{lcccccc}
\toprule
 & & & \multicolumn{2}{c}{\textbf{float32}} & \multicolumn{2}{c}{\textbf{int8 (dynamic)}} \\
\cmidrule(lr){4-5}\cmidrule(lr){6-7}
\textbf{Model} & \textbf{Ch.} & \textbf{Params} & \textbf{ms} & \textbf{MB} & \textbf{ms} & \textbf{MB} \\
\midrule
GVT-128 ($d_\mathrm{model}{=}128$) & 128 & 1{,}713{,}797 & 5.12 & 6.9 & 5.57 & 1.97 \\
\textbf{GVT-32 ($d_\mathrm{model}{=}32$)} & \textbf{32} & \textbf{115{,}109} & \textbf{0.72} & \textbf{0.6} & 1.13 & 0.29 \\
Conv(2+1)D & 128 & 245{,}237 & 1.27 & 1.0 & 3.19 & 0.32 \\
PET & 128 & 215{,}045 & 0.46 & 0.9 & 0.22 & 0.26 \\
ResNet-50 & 128 & 23{,}597{,}957 & 29.69 & 93.9 & 10.10 & 23.83 \\
\bottomrule
\end{tabular}}
\end{table}

\section{Discussion}
    \subsection{Decoding from Short Temporal Context}

The GVT decoded accurately from 100 samples (48.7~ms) of HD sEMG (Table~\ref{tab:main}), indicating that the approximately 94--100-ms contexts of previous convolutional and Transformer decoders \cite{Simpetru2024,Simpetru2024Filtering,Lin2025PET} are not necessary under the present conditions. Because neither the GVT nor the baselines were evaluated across window lengths, this shows the feasibility of short-context decoding, not a minimum sufficient window or an architectural advantage under window reduction. Likewise, PET was designed for approximately 100-ms windows \cite{Lin2025PET}, so its lower accuracy here (Table~\ref{tab:baselines}) characterizes its behavior under the present protocol only.

Differences among joints and tasks delimit what the aggregate accuracy represents. Shared muscle activity and the limited independence of finger movements can make information about several joints available from overlapping activity \cite{farina2014,HagerRoss2000}. A single opposition--reposition angle captures only part of the thumb CMC motion \cite{Hollister1992}, and forearm grids cannot directly detect intrinsic hand muscles. These factors may contribute to the task-dependent errors, but their effects were not isolated.

\subsection{Spatial Redundancy and Electrode Reduction}

Retaining performance with 32 electrodes indicates that accurate decoding in this setting does not require the full spatial sampling density of the grids. The similar performance of subsets with different spatial configurations (Table~\ref{tab:main}, Fig.~\ref{fig:globalElecHeatmap}) is consistent with spatial redundancy: volume conduction and overlapping detection volumes correlate neighboring surface recordings \cite{farina2014,Stango2015}, so different subsets can capture overlapping information. The loss relative to the GVT-128 ($0.008$ with the top-32 subset and $0.009$--$0.011$ with the random subsets) was larger than the differences among retained subsets (at most $0.003$), and the five fixed subsets together covered most of the grids, so a single privileged configuration is an unlikely explanation. This does not rule out important recording sites, because retraining may compensate for their removal, and placement remains consequential: all subsets came from the same two grids, and smaller sets or different coverage were not evaluated.

The extent of this redundancy depends on the decoding problem. S{\^\i}mpetru et al.\ reported pronounced losses with aggressive electrode ablation in hand-kinematics estimation, whereas some differential spatial filters preserved accuracy \cite{Simpetru2024Filtering}. Baracat et al.\ retained much of the full-array performance in finger-force regression with 32 of 256 channels \cite{Baracat2024ChannelSelection}, and channel reduction has also been useful in proportional wrist control \cite{Hwang2014}. The number of electrodes required therefore depends on the task, muscle coverage, outputs, signal representation, and decoder.

Reducing the number of electrodes constrains acquisition, whereas reducing the latent dimension accounts for most of the reduction in model size. With the same 32 electrodes, reducing $d_\mathrm{model}$ from 128 to 32 removed approximately 93\% of the parameters at a cost of $0.002$ in $R^2$ after smoothing (18/21, $p_\mathrm{Holm} = 0.015$), whereas electrode reduction at fixed $d_\mathrm{model}$ accounted for the larger share of the loss ($0.006$; Supplementary Table~S1). These results support compact architectures for efficient myoelectric decoding \cite{Lin2025a,Fasulo2025TinyMyo}, although the sequential comparison does not estimate the interaction between the two reductions.

Gradient saliency measures the local sensitivity of the loss to the input \cite{Simonyan2014}, not an electrode's unique information or causal contribution, and attribution maps depend on the model, input representation, and evaluation procedure \cite{Adebayo2018,Kindermans2019,Hooker2019}. A stable ranking therefore need not identify a uniquely informative subset when the input is redundant, and the variability of the Markowitz solutions shows that optimizing a saliency-based criterion need not maximize decoding accuracy. The learned per-window selector still requires the full array, so its accuracy is not evidence for a physical 32-electrode system.

\subsection{Temporal Order and Architecture}

In the exploratory ablation, removing the temporal positional embedding had a larger effect than removing either attention block or changing the token, mask, or readout (Supplementary Table~S4), suggesting that sample-position information matters more than any single attention component. Content-only self-attention is permutation-equivariant \cite{NIPS2017_3f5ee243}, and although causal masking can provide implicit positional cues \cite{Haviv2022}, the explicit embedding was still beneficial here. In time-series Transformers, the usefulness of positional encodings depends on the data and architecture \cite{Irani2026PositionalEncoding}, so learned, fixed, and relative encodings would require direct comparison for sEMG regression. Because the ablation used six participants and one-fifth of the training windows, these conclusions remain conditional on that reduced experiment.

Temporal structure is physiologically plausible given the dynamical relation between muscle activation and movement \cite{Ngeo2014}, but the experiments do not identify which temporal features the model uses or separate them from the regularities of the paced tasks. Likewise, latent-feature attention weights describe learned channel combinations, not electrode importance \cite{Jain2019,Wiegreffe2019}.

\subsection{Generalization Across Participants}

The contrast between accurate participant-specific decoding and much poorer LOSO performance (Table~\ref{tab:loso}) makes transfer across participants a more immediate problem than further compression. Anatomy, the volume conductor, electrode-to-muscle alignment, and movement strategies can all change the relationship between surface recordings and kinematics \cite{farina2014}, and the present comparison does not isolate them. The 128-electrode configuration did not substantially close the gap, although capacity, spatial sampling, and the LOSO stopping criterion cannot be separated. Continuous-regression studies have addressed this problem with adversarial adaptation \cite{LinHe2024TransferLearning} and lifelong learning \cite{Chen2024Lifelong}, which motivates evaluating target-user adaptation with the GVT.

The shared model retained accuracy close to the participant-specific reference when every evaluated participant contributed training data (Supplementary Table~S1). Because the shared and reference models differed in latent dimension, and the shared and LOSO protocols in validation and training duration, the contrast cannot be attributed solely to target-user data, and the amount of new-user data required for adaptation remains untested.

The only left-handed participant (P5) was not decoded in LOSO, and remapping the extensor grid improved the predictions only partially. With a single left-handed participant, handedness, array orientation, and individual anatomy cannot be separated. Other participants with poor LOSO performance had typical saliency maps (e.g., P15; Supplementary Fig.~S3), so atypical maps do not provide a general explanation for transfer failure.

\subsection{Implications for Wearable and Real-Time Control}

The practical contribution lies in combining short windows, fewer electrodes, and low inference cost. Because the ResNet-50 achieved similar accuracy, the evidence favors the GVT's accuracy relative to its computational requirements rather than a general advantage in accuracy (Tables~\ref{tab:baselines} and~\ref{tab:model_efficiency}). Efficient Transformers for continuous kinematics have been evaluated on embedded processors \cite{Lin2025a}. Our laptop measurements support comparative feasibility but not embedded latency, battery life, or power consumption.

The target precedes the window end by approximately 1.5~ms, and the moving average adds a fixed delay of approximately 29~ms; online use would also require causal preprocessing, and total latency will additionally depend on acquisition, transmission, actuation, and feedback. Because controller delay can impair prosthesis performance \cite{Farrell2007}, usefulness must be demonstrated with the entire deployed pipeline in closed loop, including movement transitions, user corrections, and sustained use.

\subsection{Limitations}
\label{sec:limitations}

The dataset comprised non-disabled participants performing controlled, periodic movements in a single session, so generalization to natural movements, clinical populations, electrode repositioning, and inter-session variability remains unknown \cite{Campbell2020Confounding,Rolandino2026HDEMG}. The cohort included only one left-handed participant (P5), and each participant was recorded only on the dominant side, so the effects of handedness and recording side on cross-participant decoding could not be assessed, and the LOSO results mainly describe transfer among right-handed participants. The preprocessing and normalization were designed for offline analysis: zero-phase filtering is non-causal, and trial-wise normalization uses statistics that would be unavailable during prospective online use \cite{Merletti2020Preprocessing}. Trial-wise normalization may also attenuate physiologically relevant differences in EMG amplitude \cite{Besomi2020,Campbell2020Confounding} and simplify regression by reducing inter-trial variability in movement amplitude, so the reported performance may be optimistic relative to fixed participant-level normalization, by an amount that remains to be quantified.

\section{Conclusion}
    The Global View Transformer (GVT) supported accurate continuous decoding of five finger-joint angles using 48.7-ms HD sEMG input windows. Jointly reducing the number of input electrodes and latent dimension from 128 to 32 largely preserved accuracy while substantially lowering model size and CPU inference time. Performance varied little among the evaluated 32-electrode subsets within the original recording arrangement. A shared decoder retained high accuracy for participants represented during training, whereas LOSO performance remained substantially lower. These findings motivate further evaluation of GVT for wearable myoelectric interfaces, with cross-participant adaptation, causal processing, embedded implementation, and closed-loop validation as priorities.

\section{Data and Code Availability}

The dataset is publicly available \cite{AvilesCarrilloDataset2026} and the algorithm code can be accessed at \url{https://github.com/lujoba/emg_estimator}.

\section{Acknowledgements}
    R. G. Molinari holds a postdoctoral fellowship from the Ministério Público do Trabalho (MPT) through agreement PA-PROMO 002118.2019. L. A. Elias is a Research Productivity Fellow of CNPq (process number \#316320/2023-4). Kinematic data were recorded using the Vicon Motion Capture System, which is a Multiuser Equipment installed in the Neural Engineering Research Lab and funded by FAPESP (process number \#2020/13293-0).

\ifCLASSOPTIONcaptionsoff
  \newpage
\fi

\printbibliography

\end{document}